\documentclass[aps,pra,reprint,superscriptaddress,longbibliography,floatfix]{revtex4-2}

\usepackage[T1]{fontenc}
\usepackage[utf8]{inputenc}
\usepackage{lmodern}
\usepackage{amsmath,amssymb,mathtools,bm}
\usepackage{graphicx}
\usepackage{xcolor}
\usepackage{booktabs}
\usepackage{hyperref}

\hypersetup{
  colorlinks=true,
  linkcolor=blue,
  citecolor=blue,
  urlcolor=blue,
  pdftitle={Reconfigurable Time-Bin Fusion: From Swapping to Four-Photon GHZ States}
}

\newcommand{\ket}[1]{\left|#1\right\rangle}

\newcommand{\Tr}{\operatorname{Tr}}
\newcommand{\GHZ}{\mathrm{GHZ}}
\newcommand{\E}{\mathrm{E}}
\newcommand{\Lbin}{\mathrm{L}}

\begin{document}

\title{Reconfigurable Time-Bin Fusion: From Swapping to Four-Photon GHZ States}

\author{Romain Dalidet}
\author{Anthony Martin}
\author{Olivier Alibart}
\author{Laurent Labont\'e}
\email{laurent.labonte@univ-cotedazur.fr}
\author{S\'ebastien Tanzilli}
\affiliation{Universit\'e C\^ote d'Azur, CNRS, Institut de Physique de Nice (INPHYNI), Nice, France}

\date{\today}

\begin{abstract}
Photonic quantum architectures require the ability to distribute entanglement and extend it to larger quantum states. Here, we demonstrate an all-fiber telecom fusion node that enables both entanglement swapping and multipartite entanglement generation through electrical control of a single electro-optic switch. By simply enabling or disabling its radio-frequency drive, the same optical circuit can either establish entanglement between photons that never interacted or fuse two entangled photon pairs into a four-photon Greenberger–Horne–Zeilinger (GHZ) state. We experimentally demonstrate both operations, achieving a Bell-state fidelity of 0.90 ± 0.02 and a four-photon GHZ-state fidelity of 0.82 ± 0.02. Complete quantum state tomography certifies genuine four-partite entanglement. To our knowledge, this work presents the first generation and complete characterization of a four-photon time-bin GHZ state, while demonstrating its realization in a telecom-compatible all-fiber architecture. Beyond this demonstration, our results establish a versatile approach to manipulating and extending entanglement within a shared photonic architecture, opening new perspectives for modular fiber-based quantum networks and scalable photonic quantum information processing.
\end{abstract}

\maketitle

\section{Introduction}

Distributing and growing entanglement are two fundamental tasks in photonic quantum architectures. Entanglement swapping, originally proposed in Ref.~\cite{Zukowski1993} and demonstrated in Ref.~\cite{Pan1998}, enables entanglement between photons that never interacted. Complementary fusion operations connect smaller entangled resources into multipartite states, as required for photonic graph-state generation, all-photonic repeaters, and fusion-based quantum computing~\cite{Adcock2019,Thomas2024,Azuma2015,Browne2005,Bartolucci2023}. The ability to select between these operations within a common programmable circuit has been demonstrated using path-encoded qubits on a silicon chip~\cite{Llewellyn2020}. Extending this functionality to time-bin qubits is particularly attractive for fiber-based quantum networks, owing to their resilience to polarization fluctuations and natural compatibility with telecom fiber infrastructure~\cite{Brendel1999,Yu2024,Xavier2025}.

While entanglement swapping with time-bin and energy-time qubits is well established~\cite{deRiedmatten2005,Halder2007,Jin2015,Sun2017,Samara2021}, growing time-bin entanglement into larger states remains less explored. Greenberger--Horne--Zeilinger (GHZ) states, central to tests of multipartite quantum nonlocality~\cite{Greenberger1989,Mermin1990}, are resources for quantum secret sharing~\cite{Hillery1999}, conference-key agreement~\cite{Proietti2021,Pickston2023}, and distributed sensing~\cite{Komar2014,Kim2024}. Photonic GHZ experiments have predominantly relied on polarization encoding, progressing from three~\cite{Bouwmeester1999,Pan2000} to four~\cite{Zhao2003,dosSantosMartins:25} and larger numbers of photons~\cite{Wang2016,Zhong2018}, while integrated photonics has enabled high-fidelity four-photon GHZ generation and complete tomography~\cite{Pont2024}.

Electro-optic switches offer a natural route to time-bin fusion by controlling the routing of individual temporal modes. Time-bin entangling gates based on such switches have been proposed and demonstrated~\cite{Takesue2014,Lo2018,Lo2020}, and a three-photon time-bin GHZ state has been generated using a photon pair and an attenuated coherent state~\cite{Lo2023}. Four-photon time-bin states have also been reconstructed, but as products of two Bell pairs rather than as genuinely four-partite entangled states~\cite{Reimer2016,Fang2026}.

Here we demonstrate an all-fiber telecom node that selects between entanglement swapping and multipartite fusion by enabling or disabling the radio-frequency (RF) drive of a single electro-optic switch. Both operations use the same two sources and the same fusion circuit. Complete state tomography validates each operating mode. To our knowledge, this work reports the first generation and full characterization of a four-photon time-bin GHZ state.

\section{Reconfigurable time-bin fusion platform}
\label{sec:platform}

\begin{figure*}[t]
  \centering
  \includegraphics[width=0.9\textwidth]{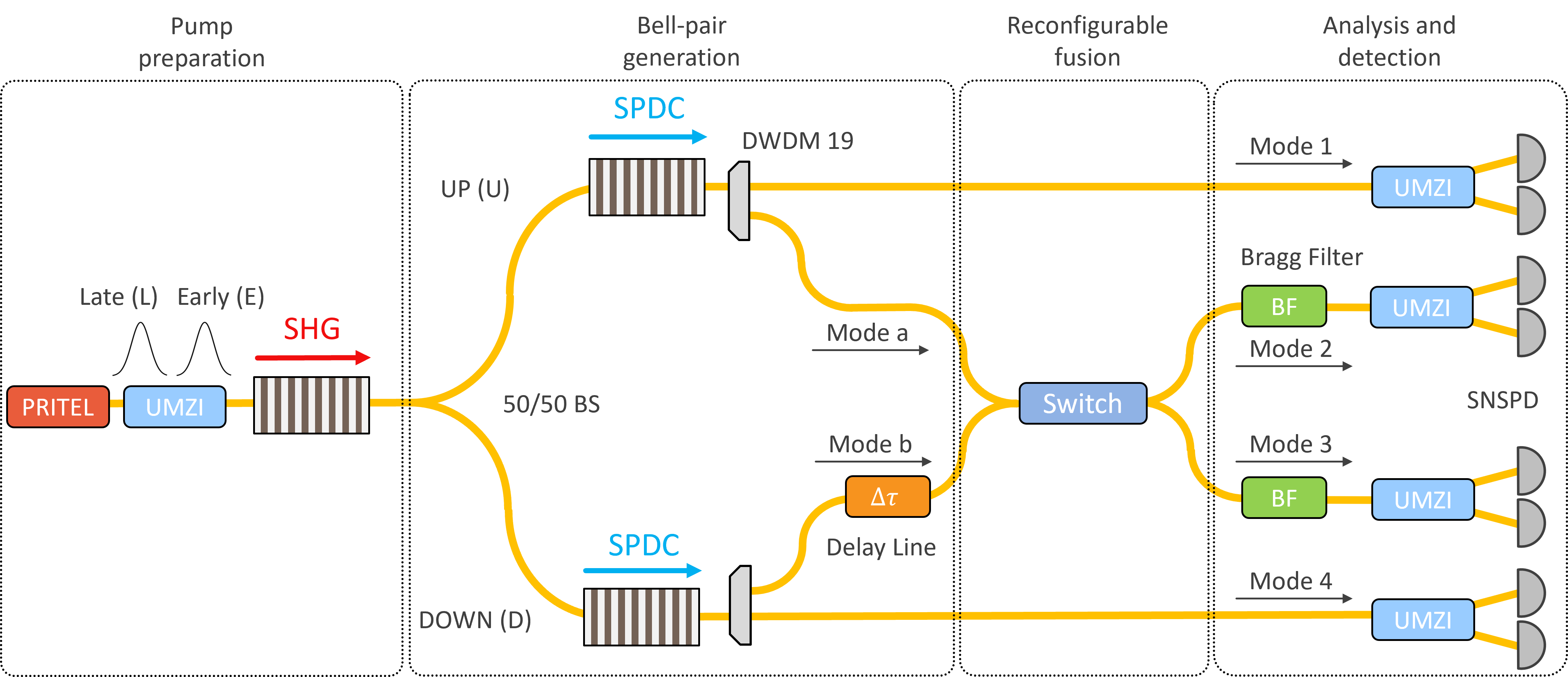}
  \caption{All-fiber experimental architecture comprising four functional stages: pump preparation, Bell-pair generation, reconfigurable fusion, and state analysis and detection. The central $2\times2$ electro-optic switch operates either as a balanced beam splitter (RF OFF) for HOM interference and entanglement swapping, or as a time-dependent optical router (RF ON) for four-photon GHZ generation. Modes $a$ and $b$ denote the switch inputs, modes $2$ and $3$ its outputs, and modes $1$ and $4$ the outer modes.}
  \label{fig:setup}
\end{figure*}

Figure~\ref{fig:setup} shows the experimental architecture, centered on a polarization-maintaining (PM) $2\times2$ electro-optic switch. The device operates either as a static balanced beam splitter (RF OFF) or as a time-dependent optical router under synchronized modulation (RF ON).

Pump preparation relies on a picosecond fiber laser (Pritel), centered at $1560.62\,\mathrm{nm}$ and operating at a repetition rate of $625\,\mathrm{MHz}$. An unbalanced Mach--Zehnder interferometer (UMZI) prepares each pump pulse in a coherent superposition of early ($\E$) and late ($\Lbin$) time bins separated by $\Delta t\simeq400\,\mathrm{ps}$ (free spectral range of $2.5\,\mathrm{GHz}$). The pump is then frequency doubled via second-harmonic generation (SHG) in a periodically poled lithium-niobate (PPLN) waveguide. The input pump power quoted throughout is measured at the entrance of this waveguide.

The resulting field at $780.31\,\mathrm{nm}$ is split by a balanced fiber beam splitter between two type-0 spontaneous parametric down-conversion (SPDC) PPLN waveguides, denoted upper ($U$) and lower ($D$), generating time-bin Bell pairs at non-degenerate telecom wavelengths. ITU-channel-19 dense wavelength-division multiplexers (DWDMs) transmit the outer photons into modes 1 and 4 and reflect their partners towards the fusion stage through modes $a$ and $b$. An optical delay line (ODL) in mode $b$ adjusts their relative arrival time. With the RF drive disabled, the DC bias sets the switch to its $50/50$ operating point. Each switch output (modes 2 and 3) is filtered by a $20\,\mathrm{GHz}$ PM fiber Bragg grating centered on ITU channel~23.

Time-bin analysis is performed using UMZIs matched to the preparation delay (see Sec.~\ref{supp:UMZI} of the Supplemental Material). Both outputs of each analyzer are monitored by superconducting nanowire single-photon detectors (SNSPDs), retaining all port outcomes. Swapping and GHZ measurements use six and eight detectors, respectively. All functional components are fiber-pigtailed, requiring no free-space alignment between modules.

To benchmark the indistinguishability of the fusion photons, we bypass the preparation and analysis UMZIs and measure heralded fourfold Hong--Ou--Mandel (HOM) interference~\cite{Hong1987,deRiedmatten2003,Kaltenbaek2006} at the static balanced switch. At $0.50\,\mathrm{mW}$, the raw visibility of $92.6\pm3.6\%$ agrees with the calculated spectral-overlap limit of $94.1\%$. The mean heralded autocorrelation of the two sources is $g_h^{(2)}(0)\simeq0.04$. The complete power-dependent characterization and spectral model are given in Sec.~\ref{supp:hom} of the Supplemental Material.

Both fusion operations start from the same quantum resource. In the low-gain regime, the two sources generate the time-bin Bell pairs
\begin{equation}
  \begin{aligned}
    \ket{\Phi_U}_{1a}&=\frac{\ket{\E\E}_{1a}+e^{i2\phi_p}\ket{\Lbin\Lbin}_{1a}}{\sqrt{2}},\\
    \ket{\Phi_D}_{b4}&=\frac{\ket{\E\E}_{b4}+e^{i2\phi_p}\ket{\Lbin\Lbin}_{b4}}{\sqrt{2}},
  \end{aligned}
  \label{eq:bell-pairs}
\end{equation}
where $\phi_p$ is the phase acquired in the telecom preparation UMZI, doubled during SHG and coherently transferred to both pairs. Conditioned on one pair from each source, the common input state is
\begin{align}
  \ket{\Psi_{\mathrm{in}}}_{1ab4}
  &=\ket{\Phi_U}_{1a}\otimes\ket{\Phi_D}_{b4} \notag\\
  &=\frac{1}{2}\big(
  \ket{\E\E\E\E}_{1ab4}
  +e^{i2\phi_p}\ket{\E\E\Lbin\Lbin}_{1ab4} \notag\\
  &+e^{i2\phi_p}\ket{\Lbin\Lbin\E\E}_{1ab4}
  +e^{i4\phi_p}\ket{\Lbin\Lbin\Lbin\Lbin}_{1ab4}
  \big).
  \label{eq:prefusion-state}
\end{align}
Starting from this common input state, we investigate the two operating modes of the switch.

\section{Static mode: entanglement swapping}
\label{sec:swapping}

With the RF drive disabled, the balanced switch enables a Bell-state projection on the fusion photons. Detecting one photon in each output port and in opposite time bins projects modes $a$ and $b$ onto the antisymmetric Bell state, preparing the outer photons in
\begin{equation}
  \ket{\psi^-}_{14}=
  \frac{\ket{\E\Lbin}_{14}-\ket{\Lbin\E}_{14}}{\sqrt{2}},
  \label{eq:swapped-state}
\end{equation}
up to a local phase convention. The pump phase cancels out, leaving the measured interference phase $\Phi_{\mathrm{swap}}=\phi_1-\phi_4$, where $\phi_j$ is the phase of analyzer $j$. The full transformation is derived in Sec.~\ref{supp:swapping} of the Supplemental Material.

\begin{figure}[t]
  \centering
  \includegraphics[width=0.9\columnwidth]{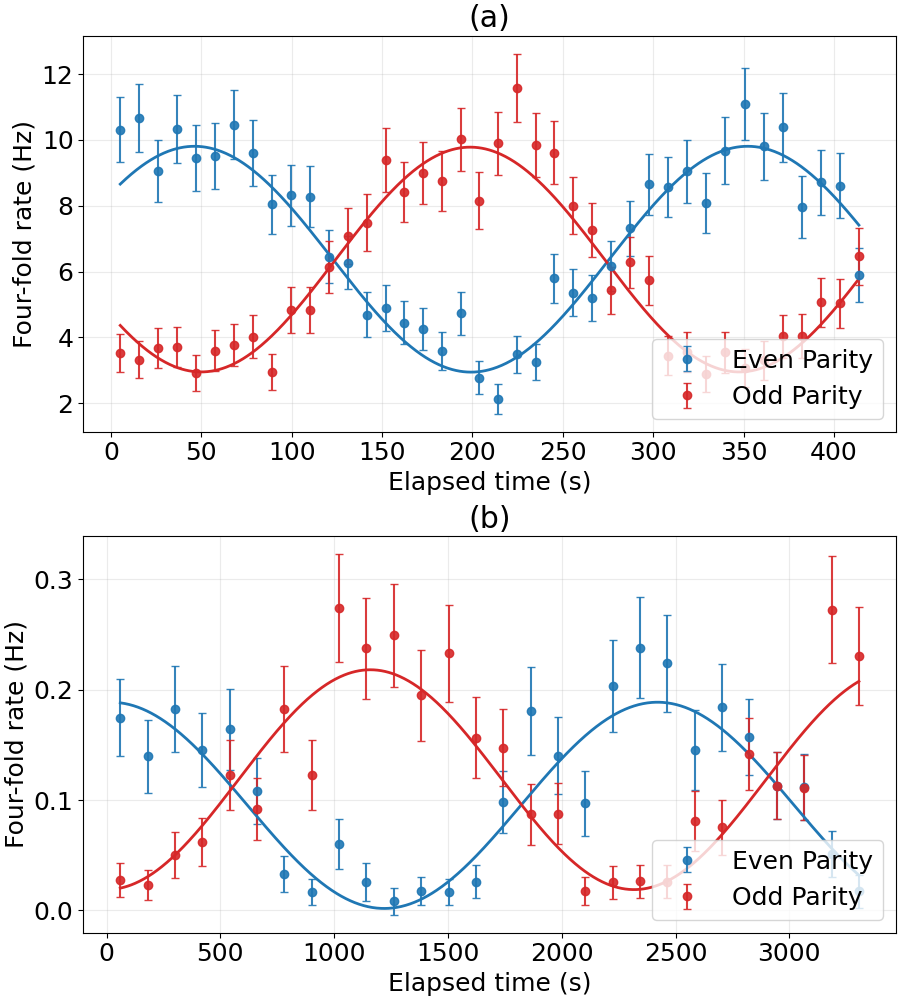}
  \caption{Raw fourfold coincidence fringes of the swapped state at input pump powers of (a) $6.50\,\mathrm{mW}$ and (b) $0.50\,\mathrm{mW}$. Solid curves are sinusoidal fits. The phase of analyzer 1 is scanned while analyzer 4 is held fixed.}
  \label{fig:swapping-fringes}
\end{figure}

The coherence between $\ket{\E\Lbin}$ and $\ket{\Lbin\E}$ is probed by recording fourfold coincidences while scanning the phase of analyzer 1. Figure~\ref{fig:swapping-fringes} shows fringes with a mean raw visibility of $91.1\pm4.2\%$ at $0.50\,\mathrm{mW}$. Increasing the input pump power to $6.50\,\mathrm{mW}$ reduces the visibility to $53.7\pm1.8\%$, consistent with increasing multi-pair emission.

\begin{figure}[t]
  \centering
  \includegraphics[width=0.45\textwidth]{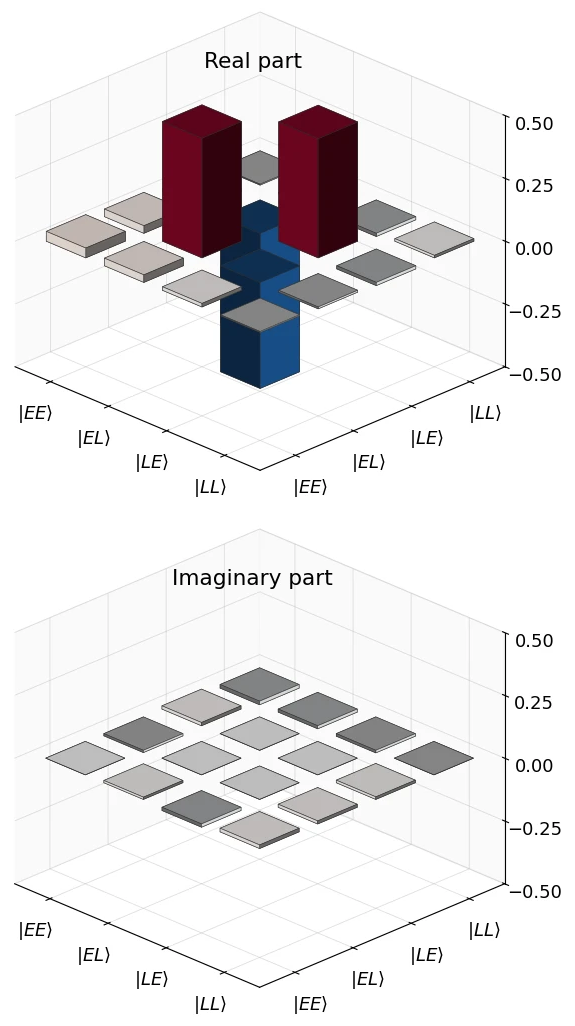}
  \caption{Reconstructed density matrix of the swapped two-photon state at an input pump power of $0.50\,\mathrm{mW}$.}
  \label{fig:swapping-tomography}
\end{figure}

Complete two-qubit tomography at $0.50\,\mathrm{mW}$ requires only four analyzer settings ($XX$, $XY$, $YX$, and $YY$), as the non-interfering lateral peaks simultaneously provide $Z$-basis outcomes. The maximum-likelihood reconstruction~\cite{Hradil1997,James2001} shown in Fig.~\ref{fig:swapping-tomography} yields a phase-optimized Bell-state fidelity of $F_{\mathrm{swap}}^{\max}=0.90\pm0.02$ and a purity of $\mathcal{P}=\Tr(\rho_{14}^2)=0.82\pm0.03$. The fidelity exceeds the separable bound of $1/2$, certifying entanglement between the outer photons. The reconstruction, fidelity optimization, and statistical uncertainties are described in Sec.~\ref{supp:tomography} of the Supplemental Material.

\section{Active mode: four-photon GHZ fusion}
\label{sec:ghz}

Enabling the RF drive changes the function of the switch: rather than enabling a Bell-state projection, it now routes the fusion photons according to their time bins, allowing entanglement to extend across all four photons. The switch is driven at $f_{\mathrm{sw}}=1.25\,\mathrm{GHz}$, twice the laser repetition rate. Since $\Delta t\simeq400\,\mathrm{ps}=1/(2f_{\mathrm{sw}})$, early and late wave packets experience opposite routing configurations, repeated for each laser pulse. The laser and switch clocks are phase-locked to a common timing reference, and their relative electrical phase aligns the photons with the routing windows.

In the convention of Fig.~\ref{fig:setup}, the switch thus implements the transformations
\begin{align}
  \ket{\E}_a&\longrightarrow\ket{\E}_3,
  &\ket{\E}_b&\longrightarrow\ket{\E}_2,\nonumber\\
  \ket{\Lbin}_a&\longrightarrow\ket{\Lbin}_2,
  &\ket{\Lbin}_b&\longrightarrow\ket{\Lbin}_3.
  \label{eq:switch-map}
\end{align}
Applying this transformation to the common input state [Eq.~\eqref{eq:prefusion-state}] gives
\begin{align}
  \ket{\Psi}
  &=\frac{1}{2}\big(
  \ket{\E\E\E\E}_{1234}
  +e^{i2\phi_p}\ket{\E}_1\ket{0}_2\ket{\E\Lbin}_3\ket{\Lbin}_4 \notag\\
  &+e^{i2\phi_p}\ket{\Lbin}_1\ket{\E\Lbin}_2\ket{0}_3\ket{\E}_4
  +e^{i4\phi_p}\ket{\Lbin\Lbin\Lbin\Lbin}_{1234}
  \big),
  \label{eq:post-switch-state}
\end{align}
where $\ket{\E\Lbin}_j$ denotes two photons in different time bins of spatial mode $j$. The cross-time amplitudes route both fusion photons to the same output, while the equal-time amplitudes populate all four modes. Four-mode postselection therefore retains the coherent all-early and all-late contributions, yielding
\begin{equation}
  \ket{\GHZ_4}_{1234}
  =\frac{\ket{\E\E\E\E}_{1234}+e^{i\Phi_{\mathrm{tot}}}\ket{\Lbin\Lbin\Lbin\Lbin}_{1234}}{\sqrt{2}},
  \label{eq:ghz4}
\end{equation}
where the relative phase governing the measured four-photon interference is
\begin{equation}
  \Phi_{\mathrm{tot}}=4\phi_p-\phi_1-\phi_2-\phi_3-\phi_4,
  \label{eq:ghz-phase}
\end{equation}
The factor of four in the pump phase arises from SHG and its transfer to both SPDC pairs. Assuming one photon pair is generated by each source and neglecting optical losses, the success probability of the fusion operation is $50\%$.

\begin{figure}[t]
  \centering
  \includegraphics[width=0.9\columnwidth]{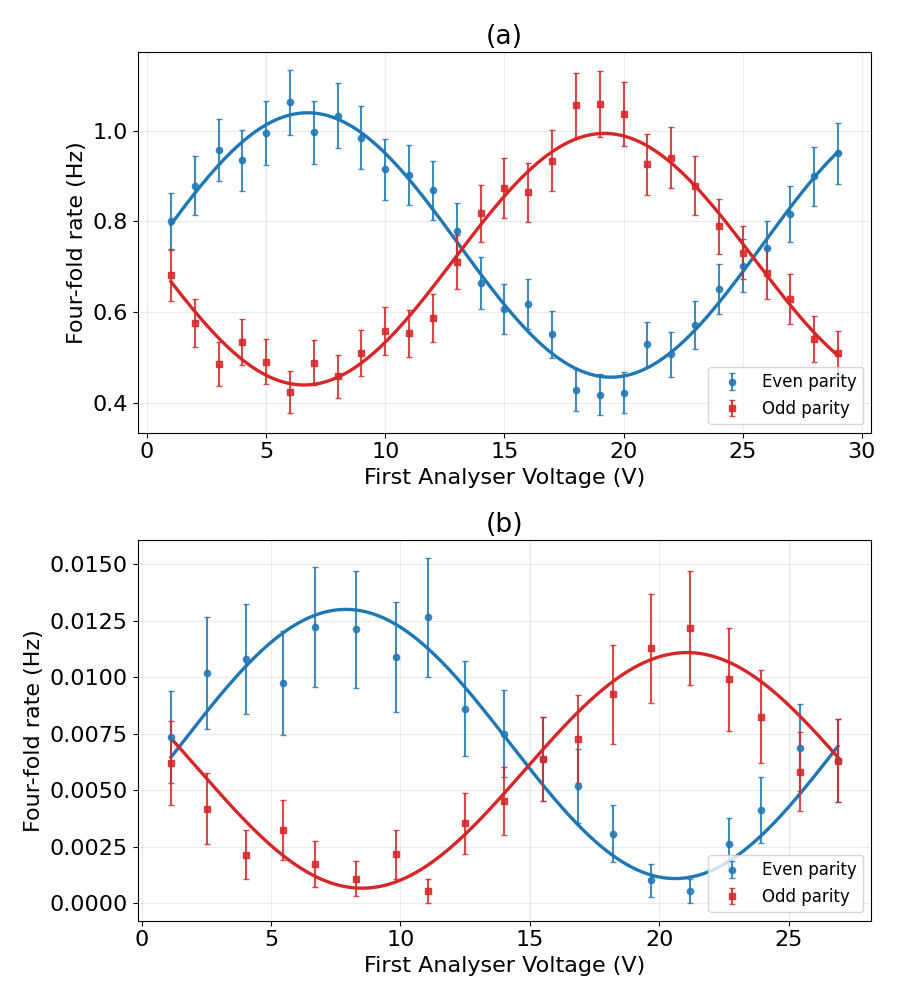}
  \caption{Raw fourfold coincidence fringes obtained with active temporal fusion at input pump powers of (a) $6.50\,\mathrm{mW}$ and (b) $0.50\,\mathrm{mW}$. The phase of analyzer 1 is scanned while the other interferometers are held fixed. Solid curves are sinusoidal fits. The fitted visibilities are $V_{+}=39.0\pm1.2\%$ and $V_{-}=38.8\pm1.4\%$ at $6.50\,\mathrm{mW}$, and $V_{+}=84.4\pm4.0\%$ and $V_{-}=88.5\pm6.3\%$ at $0.50\,\mathrm{mW}$.}
  \label{fig:ghz-fringes}
\end{figure}

The coherence between $\ket{\E\E\E\E}$ and $\ket{\Lbin\Lbin\Lbin\Lbin}$ is probed by recording fourfold coincidences while scanning the phase of analyzer 1. At $0.50\,\mathrm{mW}$, the resulting fringes shown in Fig.~\ref{fig:ghz-fringes} exhibit a mean raw visibility of $86.5\pm3.7\%$. Increasing the input pump power to $6.50\,\mathrm{mW}$ raises the mean fourfold rate from approximately $0.013\,\mathrm{Hz}$ to $1.47\,\mathrm{Hz}$, while the visibility decreases to $38.9\pm0.9\%$.

\begin{figure}[t]
  \centering
  \includegraphics[width=0.45\textwidth]{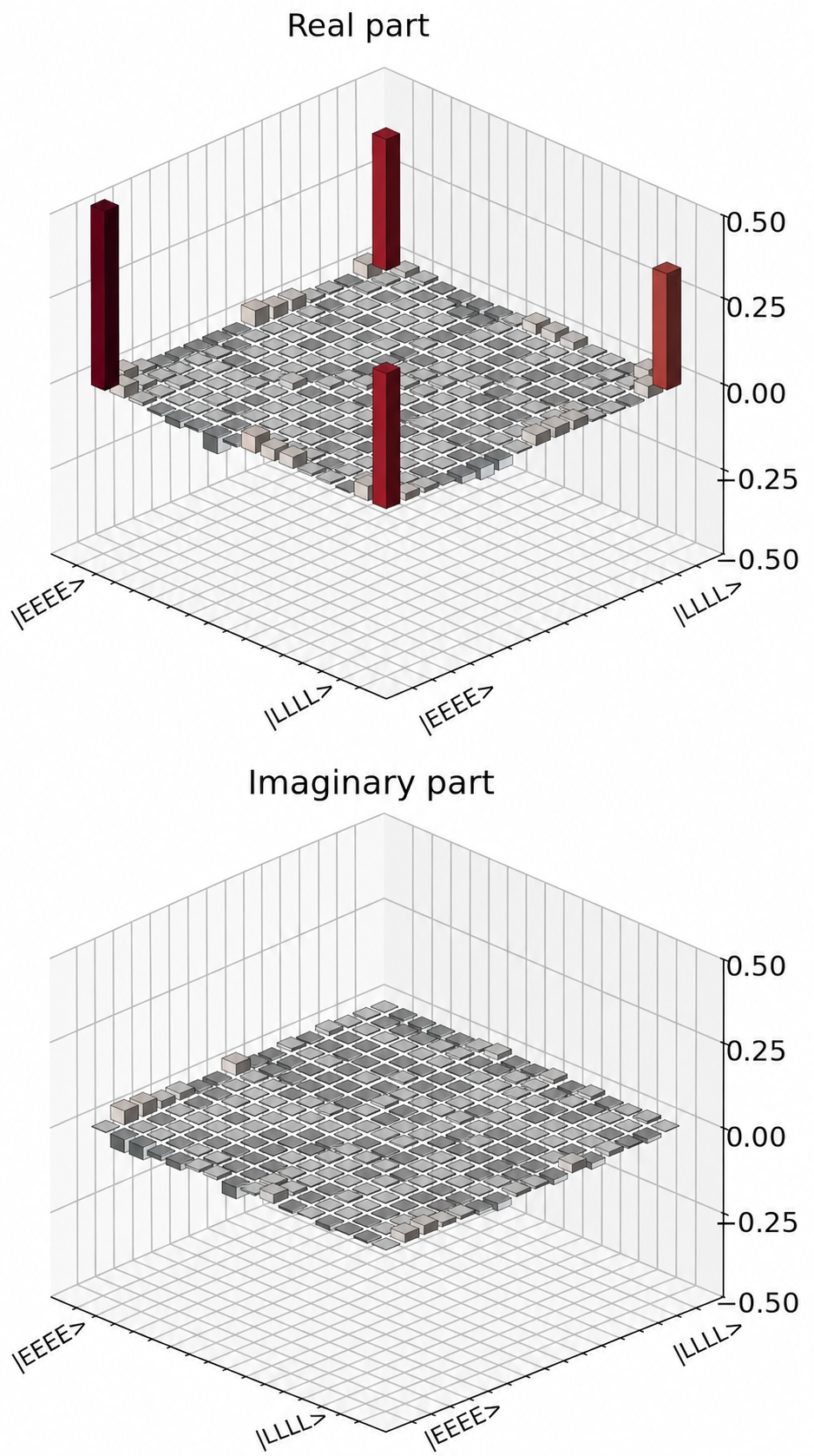}
  \caption{Reconstructed density matrix of the four-photon time-bin GHZ state at an input pump power of $0.50\,\mathrm{mW}$.}
  \label{fig:ghz-tomography}
\end{figure}

Beyond these interference signatures, we reconstruct the full four-qubit density matrix at $0.50\,\mathrm{mW}$ using all 16 combinations of $X$ and $Y$ analyzer settings, together with the $Z$-basis information from the lateral peaks (see Sec.~\ref{supp:tomography}). The four-photon tomography required approximately three hours of effective integration, with an average acquisition time of $680\,\mathrm{s}$ per analyzer setting. A total of 3070 fourfold coincidence events were collected across all temporal and spatial detection outcomes, corresponding to an average fourfold rate of $0.28\,\mathrm{Hz}$. The reconstruction in Fig.~\ref{fig:ghz-tomography} yields a fidelity $F_{\GHZ}^{\max}=0.82\pm0.02$ and a purity $\mathcal{P}=0.74\pm0.03$. The fidelity lies well above the biseparable bound of $1/2$~\cite{Bourennane2004,Toth2005,Guhne2009}, certifying genuine four-partite entanglement in the postselected time-bin state.

\section{Discussion}
\label{sec:discussion}

Together, the HOM, swapping, and GHZ measurements provide complementary insight into the operation of the reconfigurable fusion node. Although active routing does not rely on HOM interference, the source assignment of the photons in modes 2 and 3 is exchanged between the two GHZ amplitudes. Indistinguishability therefore remains essential to suppress which-source information and preserve the coherence of the four-photon superposition. The high HOM visibility measured at low pump power is thus relevant to both operating modes. The decrease of all three visibilities with increasing pump power, together with the measured heralded autocorrelations, indicates that multi-pair emission is an important limitation (see Sec.~\ref{supp:hom}). In the presence of loss, higher-order emissions can contribute to fourfold events without preserving the target coherence~\cite{Scarani2005}.

The two operating modes exhibit different sensitivities to amplitude and phase imperfections. An identical early--late amplitude imbalance in both sources cancels in the swapped Bell state but accumulates in the GHZ state through the product of the two pair amplitudes. Similarly, while the preparation phase cancels from the swapping interference, it enters the four-photon phase with a factor of four [Eq.~\eqref{eq:ghz-phase}]. Despite the high individual interferometric contrasts (above $99.5\%$ on average), residual phase fluctuations may therefore become relevant over the longer acquisition times required for four-photon tomography (see Sec.~\ref{supp:UMZI}). Phase optimization of the fidelity accounts for a constant phase offset, but cannot compensate for fluctuations during or between acquisitions.

Under RF modulation, the switch exhibits a measured extinction ratio of $23\,\mathrm{dB}$, corresponding to approximately $0.5\%$ residual power in the undesired output, suggesting that imperfect routing is not the dominant source of infidelity. The experimental results instead motivate improvements in source engineering, optical transmission, and interferometric stability. In particular, increasing collection and detection efficiencies would enable higher four-photon rates at lower pair-generation probabilities, simultaneously reducing the multi-pair contribution and the acquisition time. Combined with active phase stabilization and, at sufficiently high overall efficiency, photon-number-resolving detection, these improvements could enhance both the fidelity and the generation rate without modifying the underlying fusion architecture.

\section{Conclusion}

We have demonstrated two complementary entanglement operations within a single reconfigurable all-fiber telecom fusion node: entanglement swapping with a Bell-state fidelity of $0.90\pm0.02$ and four-photon time-bin GHZ generation with a fidelity of $0.82\pm0.02$, both optimized over the relative phase. Beyond the generation of genuinely four-partite time-bin entanglement, our results demonstrate that the same entangled photon-pair resources can be used either to redistribute or to grow entanglement through purely electrical control of a common optical circuit.

This ability to select the function of a fusion node without altering its optical architecture opens perspectives for modular photonic quantum networks, in which entanglement could be distributed and extended using the same elementary building blocks. Cascading or multiplexing such nodes could provide a route towards the reconfigurable generation of larger time-bin GHZ and graph states, combining the versatility of electrically controlled fusion with the intrinsic compatibility of time-bin encoding with fiber-based quantum architectures.

% ============================================================================
% Supplemental Material -- temporarily merged with the main manuscript
% ============================================================================

% Flush main-text figures before resetting the Supplemental Material counters.
\onecolumngrid
\clearpage
\twocolumngrid

\setcounter{section}{0}
\renewcommand{\thesection}{\Alph{section}}
\renewcommand{\theHsection}{supp.\Alph{section}}

\setcounter{figure}{0}
\renewcommand{\thefigure}{S\arabic{figure}}
\renewcommand{\theHfigure}{supp.figure.\arabic{figure}}

\setcounter{equation}{0}
\renewcommand{\theequation}{S\arabic{equation}}
\renewcommand{\theHequation}{supp.equation.\arabic{equation}}

\setcounter{table}{0}
\renewcommand{\thetable}{S\arabic{table}}
\renewcommand{\theHtable}{supp.table.\arabic{table}}

\begin{center}
  {\large\bfseries Supplemental Material for\\[0.4em]
  ``Reconfigurable Time-Bin Fusion: From Swapping to Four-Photon GHZ States''}
\end{center}

\section{UMZI characterization}\label{supp:UMZI}

\begin{figure}[h]
\centering
\includegraphics[width=\linewidth]{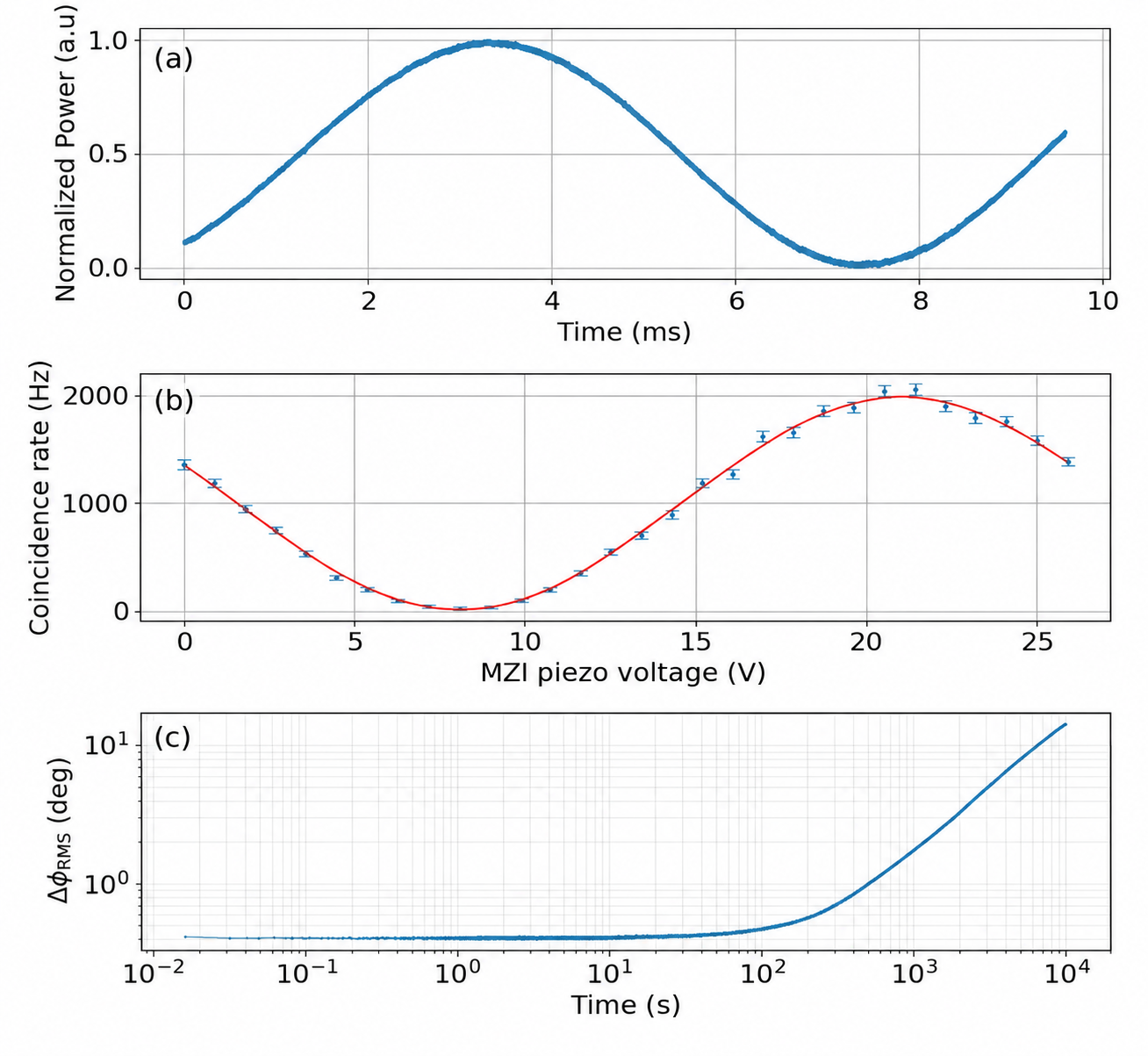}
\caption{Characterization of the unbalanced Mach--Zehnder interferometers. (a) Representative classical interference fringe obtained from a single UMZI. (b) Representative raw nonlocal Franson fringe measured between the pump-preparation UMZI and one analysis UMZI. Blue points are measured coincidence rates with statistical error bars, and the red curve is a sinusoidal fit. No accidental coincidences are subtracted. (c) Root-mean-square phase variation $\Delta\phi_{\mathrm{RMS}}(\tau)$ of a representative UMZI, obtained from a $20\,000\,\mathrm{s}$ acquisition of its two complementary outputs. Their normalized differential signal removes common-mode power fluctuations. The measurement was performed without active phase stabilization or dedicated passive isolation; time lags are shown up to half of the total acquisition duration to retain sufficient averaging statistics.}
\label{fig:UMZI}
\end{figure}

Reliable preparation and analysis of time-bin states require high-contrast interference, closely matched interferometer delays, and sufficient phase stability over the acquisition time. We therefore characterized the pump-preparation UMZI and the four analysis UMZIs using classical interference, nonlocal Franson interference, and long-term phase measurements. Each of the five UMZIs was first characterized independently using a telecom laser (frequency-locked to a rubidium-referenced transition). The phase was scanned while recording the output power, yielding an average raw classical visibility above $99.5\,\%$. A representative fringe is shown in Fig.~\ref{fig:UMZI}(a). We then characterized each analysis UMZI jointly with the preparation UMZI through energy-time nonlocal Franson interference~\cite{Franson1989}. The raw coincidence visibility, averaged over the four preparation--analysis combinations, exceeded $98.5\,\%$, without accidental-coincidence subtraction. The representative measurement in Fig.~\ref{fig:UMZI}(b) therefore confirms both the coherence of the prepared time-bin superposition and the close matching of the preparation and analysis delays. Although the individual free spectral ranges were not measured with sufficient precision to quote their mismatch directly, the consistently high Franson visibility shows that the residual delay differences are small on the scale of the photon coherence time. \\
The passive phase stability was evaluated by continuously monitoring both output ports of a representative UMZI for $20\,000\,\mathrm{s}$, without active stabilization or dedicated passive isolation. Common-mode power fluctuations were removed using the normalized differential signal
\begin{equation}
S(t)=\frac{I_1(t)-I_2(t)}{I_1(t)+I_2(t)},
\end{equation}
from which the interferometric phase $\phi(t)$ was reconstructed. Figure~\ref{fig:UMZI}(c) shows the root-mean-square phase variation
\begin{equation}
\Delta\phi_{\mathrm{RMS}}(\tau)=
\sqrt{\left\langle\left[\phi(t+\tau)-\phi(t)\right]^2\right\rangle_t}.
\end{equation}
The phase variation remains below approximately $1^\circ$ for time separations of several hundred seconds and reaches only about $15^\circ$ at $\tau=10\,000\,\mathrm{s}$, demonstrating that the residual drift occurs predominantly on long time scales. Together, the high classical and Franson visibilities and the slow free-running phase evolution confirm that the five UMZIs provide the contrast, delay matching, and stability required for the swapping and four-photon measurements. Although these drifts are negligible over short acquisition intervals, they become measurable on the time scale of the low-power GHZ fringe and tomography measurements and may therefore contribute to the observed reduction in four-photon coherence.

\section{Two-source indistinguishability and multi-pair emission}
\label{supp:hom}

\subsection*{Fourfold HOM measurements}

The photons entering the fusion switch must be indistinguishable in spectrum, arrival time, and polarization. To set their relative delay and quantify their spectral-temporal overlap, the preparation and analysis UMZIs are bypassed and the unmodulated switch is biased at $50/50$. The fourfold HOM measurement uses the two outer photons as heralds and the two switch outputs as the interference channels, with four detectors in total~\cite{Hong1987,deRiedmatten2003,Kaltenbaek2006}. For ideal balanced splitting and common filtering, the maximum HOM visibility for reduced spectral states $\rho_U$ and $\rho_D$ is $V_{\max}=\Tr(\rho_U\rho_D)$~\cite{Drago2024}. For identical reduced states, this overlap equals their spectral purity. The actual output-filter configuration is treated separately below.

\begin{figure*}[t]
  \centering
  \includegraphics[width=0.8\textwidth]{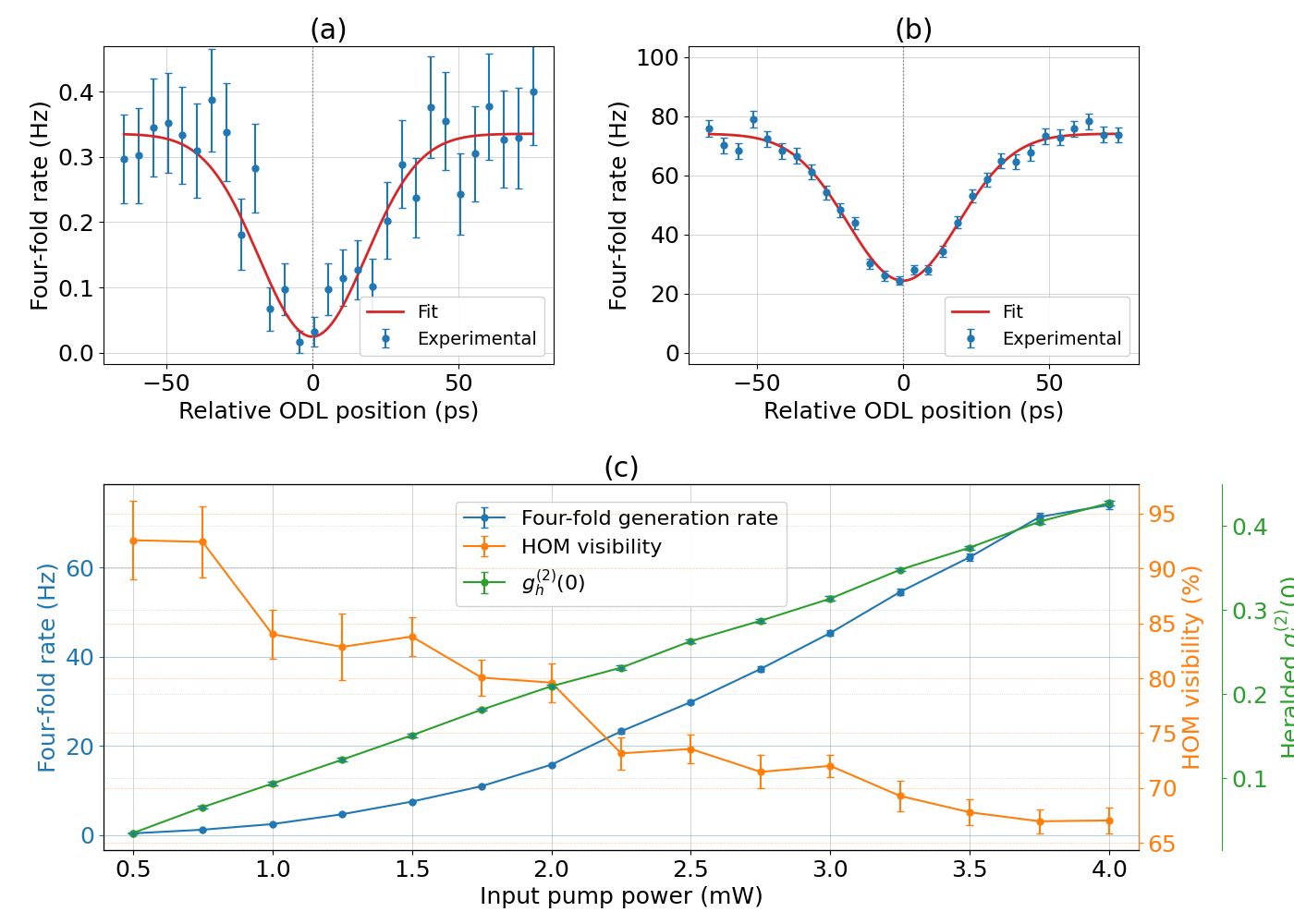}
  \caption{Fourfold HOM characterization. (a,b) HOM interference at input pump powers of $0.50\,\mathrm{mW}$ and $4.00\,\mathrm{mW}$, respectively; solid curves are Gaussian fits. (c) Distinguishable fourfold rate, raw HOM visibility, and mean heralded autocorrelation $g_h^{(2)}(0)$ of the two SPDC sources versus input pump power. Error bars are statistical.}
  \label{fig:hom}
\end{figure*}

Figure~\ref{fig:hom} shows the measured fourfold interference. At $0.50\,\mathrm{mW}$, the raw visibility reaches $92.6\pm3.6\%$ with a fitted FWHM of $43.1\,\mathrm{ps}$, consistent with the calculated spectral-overlap limit of $94.1\%$. At $4.00\,\mathrm{mW}$, the distinguishable fourfold rate increases to approximately $74\,\mathrm{Hz}$ while the visibility decreases to $67.1\pm1.2\%$. Across the power scan, the mean $g_h^{(2)}(0)$ of the two sources rises from approximately $0.04$ to $0.42$, consistent with the increasing multi-pair contribution~\cite{Scarani2005}. The spectral model, fit function, and autocorrelation measurement are detailed below.

\begin{figure*}[t]
  \centering
  \includegraphics[width=\textwidth]{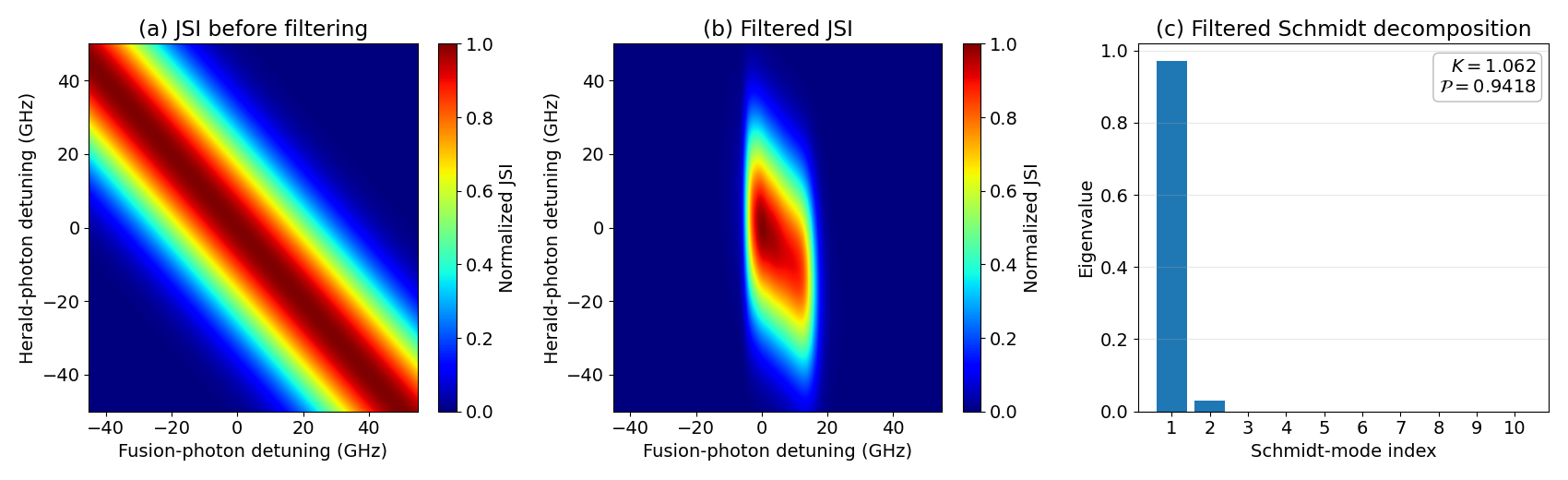}
  \caption{Spectral simulation of the fusion photons. (a) Simulated joint spectral intensity before the $20\,\mathrm{GHz}$ output filtering, within the $100\,\mathrm{GHz}$ ITU-19 herald window. (b) Filtered JSI obtained using the geometric-mean transmission of the two measured output filters. (c) Schmidt-mode weights of the representative filtered JSA. The corresponding Schmidt number and spectral purity are $K=1.062$ and $\mathcal{P}=0.9418$, respectively.}
  \label{fig:s-hom-spectral}
\end{figure*}

\subsection*{Maximum theoretical HOM visibility}

The maximum HOM visibility was estimated from the numerical joint spectral amplitude (JSA) of the photon pairs and the experimentally measured transmission spectra of the two $20\,\mathrm{GHz}$ output filters. The transform-limited telecom pump was modeled as a Gaussian field centered at $1560.62\,\mathrm{nm}$ with an intensity FWHM of $150\,\mathrm{GHz}$. Its second-harmonic spectrum was obtained from the coherent convolution of the fundamental field, including the phase-matching response of the $5\,\mathrm{cm}$ SHG waveguide. This gives a calculated pump intensity FWHM of $58.4\,\mathrm{GHz}$ at $780\,\mathrm{nm}$. The two $5\,\mathrm{cm}$ type-0 SPDC waveguides were treated as identical. Their JSA was modeled as
\begin{align}
f(\omega_h,\omega_f)& =\mathcal{N}\,
\alpha_{2\omega}(\omega_h+\omega_f)  \notag  \\ 
& \times\operatorname{sinc}\!\left[
\frac{L_{\mathrm{SPDC}}\Delta k(\omega_h,\omega_f)}{2}
\right]
D_{19}(\omega_h),
\label{eq:s-jsa}
\end{align}
where $\omega_h$ and $\omega_f$ denote the herald and fusion-photon frequencies, respectively, $\alpha_{2\omega}$ is the calculated SHG pump envelope, $D_{19}$ represents the $100\,\mathrm{GHz}$ ITU-19 herald amplitude transmission filter, and $\mathcal{N}$ normalizes the state. The phase mismatch was calculated using the extraordinary refractive index of $5\,\mathrm{mol}\,\%$ MgO-doped LiNbO$_3$ at $45\,^\circ\mathrm{C}$~\cite{Gayer2008}, with quasi-phase matching imposed at the central frequencies. Spectral phase was neglected.
Figure~\ref{fig:s-hom-spectral} illustrates the effect of the narrow fusion-photon filtering. Panel (a) shows the simulated joint spectral intensity before the $20\,\mathrm{GHz}$ filters, within the $100\,\mathrm{GHz}$ herald window. Since the two measured output-filter profiles are nearly identical, their geometric-mean intensity transmission,
\begin{equation}
T_{\mathrm{eff}}(\omega_f)
=
\sqrt{T_c(\omega_f)T_d(\omega_f)},
\end{equation}
is used only to construct the representative filtered JSI in Fig.~\ref{fig:s-hom-spectral}(b) and its Schmidt decomposition. Writing the corresponding normalized filtered JSA as~\cite{Law2000}
\begin{equation}
f_{\mathrm{eff}}(\omega_h,\omega_f)
=
\sum_k\sqrt{\lambda_k}\,
u_k(\omega_h)v_k(\omega_f),
\label{eq:s-schmidt}
\end{equation}
gives the spectral purity and Schmidt number
\begin{equation}
\mathcal{P}=\sum_k\lambda_k^2=0.9418,
\qquad
K=\frac{1}{\mathcal{P}}=1.062.
\label{eq:s-schmidt-results}
\end{equation}
The predominance of the first Schmidt mode in Fig.~\ref{fig:s-hom-spectral}(c) therefore shows that the $20\,\mathrm{GHz}$ filtering removes most of the spectral correlations relevant to the fusion photons.
In the experiment, the two narrowband filters are located after the switch and their measured profiles are not strictly identical. The final visibility is therefore calculated using both intensity-transmission operators separately. For identical input sources, the corresponding generalized spectral overlap is
\begin{equation}
\mathcal{M}_{\mathrm{spec}}
=
\frac{
\Tr\!\left(T_c\rho T_d\rho\right)
}{
\Tr\!\left(T_c\rho\right)
\Tr\!\left(T_d\rho\right)
}
=0.9413,
\label{eq:s-spectral-overlap}
\end{equation}
where $\rho$ is the reduced spectral state of either heralded fusion photon before the output filters. This treatment accounts for the actual position of the filters and retains their independently measured transmission profiles~\cite{Drago2024}. For the static balanced-switch configuration, the spectral overlap directly sets the maximum visibility,
\begin{equation}
V_{\max}
=\mathcal{M}_{\mathrm{spec}}
=0.9413.
\label{eq:s-vmax}
\end{equation}
The predicted maximum raw visibility is therefore $94.1\%$, in agreement with the measured low-power value of $92.6\pm3.6\%$.

\subsection*{HOM fitting model}

The raw fourfold coincidence rates are fitted with a Gaussian HOM dip,
\begin{equation}
C_{\mathrm{fit}}(\tau)
=
C_{\infty}
\left[
1-
V\exp\!\left(
-4\ln 2\,
\frac{(\tau-\tau_0)^2}{w^2}
\right)
\right],
\label{eq:s-hom-fit}
\end{equation}
where $C_{\infty}$ is the distinguishable-photon coincidence rate, $V$ is the raw visibility, $\tau_0$ is the zero-delay position, and $w$ is the dip FWHM.

\subsection*{Heralded second-order autocorrelation}

The multiphoton contribution of each source was independently characterized through the heralded second-order autocorrelation $g_h^{(2)}(0)$~\cite{Grangier1986}. For this measurement, one input of the fusion switch was blocked so that only one SPDC source illuminated the switch, operated at its static $50/50$ point. Considering the upper source, the corresponding ITU-19 photon was detected in mode $1$ and used as the herald, while the two switch outputs were detected in modes $2$ and $3$.
For a common acquisition duration and coincidence window, the heralded autocorrelation is calculated as
\begin{equation}
g_h^{(2)}(0)
=
\frac{N_{123}N_1}
{N_{12}N_{13}},
\label{eq:s-gh2}
\end{equation}
where $N_1$ is the number of herald detections, $N_{12}$ and $N_{13}$ are the two heralded coincidence counts, and $N_{123}$ is the triple-coincidence count. Detection efficiencies and small residual deviations from balanced splitting cancel to first order in this ratio. An ideal heralded single-photon state gives $g_h^{(2)}(0)=0$, whereas multi-pair emission produces simultaneous detections in $2$ and $3$ and increases the measured value. The rise of $g_h^{(2)}(0)$ with pump power therefore independently supports the interpretation that increasing multi-pair emission contributes to the reduction of the raw HOM visibility.

\section{Static-switch transformation and entanglement swapping}
\label{supp:swapping}

Starting from the pre-fusion state in Eq.~\eqref{eq:prefusion-state}, we first regroup the outer modes $(1,4)$ and the fusion modes $(a,b)$:
\begin{align}
\ket{\Psi_{\mathrm{in}}}_{1ab4}
&=\frac{1}{2}\big(
\ket{\E\E}_{14}\ket{\E\E}_{ab}\notag\\
&+e^{i2\phi_p}\ket{\E\Lbin}_{14}\ket{\E\Lbin}_{ab}\notag\\
&+e^{i2\phi_p}\ket{\Lbin\E}_{14}\ket{\Lbin\E}_{ab}\notag\\
&+e^{i4\phi_p}\ket{\Lbin\Lbin}_{14}\ket{\Lbin\Lbin}_{ab}
\big).
\label{eq:s-prefusion-reordered}
\end{align}
For any pair of spatial modes $(j,k)$, we define the time-bin Bell states
\begin{align}
\ket{\phi^\pm(\theta)}_{jk}
&=\frac{\ket{\E\E}_{jk}\pm e^{i\theta}\ket{\Lbin\Lbin}_{jk}}{\sqrt{2}},\\
\ket{\psi^\pm}_{jk}
&=\frac{\ket{\E\Lbin}_{jk}\pm\ket{\Lbin\E}_{jk}}{\sqrt{2}}.
\label{eq:s-bell-states}
\end{align}
Equation~\eqref{eq:s-prefusion-reordered} can then be expressed as
\begin{align}
\ket{\Psi_{\mathrm{in}}}_{1ab4}
=&\frac{1}{2} \big[
\ket{\phi^+(2\phi_p)}_{14}\ket{\phi^+(2\phi_p)}_{ab}\notag\\
&+\ket{\phi^-(2\phi_p)}_{14}\ket{\phi^-(2\phi_p)}_{ab}\notag\\
&+e^{i2\phi_p}\ket{\psi^+}_{14}\ket{\psi^+}_{ab}\notag\\
&+e^{i2\phi_p}\ket{\psi^-}_{14}\ket{\psi^-}_{ab}
\big].
\label{eq:s-swapping-decomposition}
\end{align}
The state therefore consists of four perfectly correlated Bell-state components: projecting the fusion photons onto one Bell state prepares the corresponding Bell state in the outer modes.
With the RF drive disabled and the switch biased at its static balanced operating point, we adopt the transformation
\begin{align}
\hat{a}_{a,\mu}^{\dagger}
&\longrightarrow
\frac{\hat{a}_{2,\mu}^{\dagger}+\hat{a}_{3,\mu}^{\dagger}}{\sqrt{2}},\notag\\
\hat{a}_{b,\mu}^{\dagger}
&\longrightarrow
\frac{\hat{a}_{2,\mu}^{\dagger}-\hat{a}_{3,\mu}^{\dagger}}{\sqrt{2}},
\qquad \mu\in\{\E,\Lbin\}.
\label{eq:s-static-switch-transformation}
\end{align}
Under this transformation, the antisymmetric Bell state is the only Bell component that produces one photon in each output port and in different time bins:
\begin{equation}
\ket{\psi^-}_{ab}
\longrightarrow
-\ket{\psi^-}_{23}
=
-\frac{\ket{\E\Lbin}_{23}-\ket{\Lbin\E}_{23}}{\sqrt{2}},
\label{eq:s-antisymmetric-output}
\end{equation}
where the overall minus sign depends only on the switch convention. The remaining Bell components lead to both fusion photons leaving through the same output port. Consequently, the detection of one fusion photon in each output, with one detected in the early bin and the other in the late bin, implements the projection onto $\ket{\psi^-}_{ab}$.
Applying this projection to Eq.~\eqref{eq:s-swapping-decomposition} gives
\begin{equation}
{}_{ab}\!\langle\psi^-|\Psi_{\mathrm{in}}\rangle_{1ab4}
=\frac{e^{i2\phi_p}}{2}\ket{\psi^-}_{14}.
\label{eq:s-swapped-projection}
\end{equation}
After normalization, photons 1 and 4 are therefore prepared in
\begin{equation}
\ket{\psi^-}_{14}
=\frac{\ket{\E\Lbin}_{14}-\ket{\Lbin\E}_{14}}{\sqrt{2}}.
\end{equation}
The factor $e^{i2\phi_p}$ is a global phase of the postselected state and has no observable effect. The phase introduced by the common pump-preparation UMZI therefore cancels from the swapped-state coherence, leaving the measured interference phase determined only by the relative phase of the two outer analysis UMZIs.

\section{Quantum state tomography and uncertainty estimation}
\label{supp:tomography}

Complete quantum state tomography is performed using the 
$2^n$ combinations of local $X$ and $Y$ analyzer settings, 
corresponding to four settings for the swapped state and 
sixteen for the four-photon GHZ state. The central 
interference peak resolves the two equatorial outcomes 
through the complementary UMZI outputs, while the 
non-interfering lateral peaks, summed over both output 
ports, provide the $Z$-basis outcomes. Combining these 
temporal and spatial detection outcomes gives access to 
all local Pauli-basis combinations, enabling full state 
reconstruction without assuming a particular structure 
of the density matrix.

Physical density matrices are reconstructed by maximum-
likelihood estimation~\cite{Hradil1997,James2001}, imposing 
positivity and unit trace. Relative detection efficiencies 
are estimated from the lateral peaks and accounted for 
in the reconstruction. The outcome probabilities are 
normalized within each measurement basis or setting, 
allowing for variations in the total coincidence rate 
between acquisitions. No accidental coincidences are 
subtracted.

Since the absolute interferometric phases are not 
independently calibrated, fidelities are maximized over 
the relative phase of the target state. For a state of 
the form $(\ket{u}+e^{i\theta}\ket{v})/\sqrt{2}$, the 
phase-optimized fidelity is
\begin{equation}
  F^{\max}=\frac{\rho_{u,u}+\rho_{v,v}}{2}
  +|\rho_{u,v}|,
  \label{eq:s-fidelity}
\end{equation}
where $\ket{u}$ and $\ket{v}$ correspond to the two 
components of the target Bell or GHZ state. For 
visualization, a local phase rotation aligns the 
reconstructed states with the canonical $\ket{\psi^-}$ 
and $\ket{\GHZ_4}$ targets, respectively, preserving 
their phase-optimized fidelity, purity, and entanglement 
properties.

Statistical uncertainties are obtained from 300 bootstrap 
reconstructions by independently resampling the measured 
coincidence counts according to Poisson statistics. The 
reported uncertainties correspond to one standard 
deviation of the resulting distributions.

Finally, as an independent cross-check of the maximum-likelihood reconstruction, we also estimate the GHZ fidelity directly from the measured populations and the sixteen four-photon equatorial correlations, without imposing positivity of the density matrix. Using the same detection-efficiency corrections and Poisson resampling procedure, we obtain $F_{\GHZ}^{\max}=0.82\pm0.03$, in excellent agreement with the tomographic result.

\end{document}